\documentclass[conference]{IEEEtran}
\pdfoutput=1

\usepackage[T1]{fontenc}
\usepackage[utf8]{inputenc}
\usepackage{cite}
\usepackage{amsmath,amssymb}
\usepackage[scaled=0.83]{beramono}
\usepackage{booktabs}
\usepackage{tabularx}
\usepackage{array}
\usepackage{listings}
\usepackage{xcolor}
\usepackage{tikz}
\usetikzlibrary{arrows.meta,positioning,calc}
\usepackage{pgfplots}
\pgfplotsset{compat=1.18}
\usepackage[hyphens]{url}
\usepackage[hidelinks]{hyperref}
\usepackage{orcidlink}
\usepackage{microtype}
\DisableLigatures{encoding = T1, family = tt*}

\definecolor{aonblue}{RGB}{28,69,135}
\definecolor{timrust}{RGB}{175,65,25}
\definecolor{upfteal}{RGB}{0,115,115}
\definecolor{hazred}{RGB}{175,30,30}

\let\origunderscore\_
\newcommand{\ubrk}{\origunderscore\allowbreak}
\DeclareRobustCommand{\code}[1]{\texorpdfstring{\ifmmode\texttt{#1}\else{\begingroup\let\_\ubrk\fontshape{n}\ttfamily #1\endgroup}\fi}{#1}}
\newcommand{\sectionproof}[2]{%
  \par\smallskip\noindent
  \begin{tikzpicture}[baseline]
    \node[anchor=north west, inner xsep=5pt, inner ysep=3pt,
          text width=\dimexpr\columnwidth-11pt\relax,
          fill=upfteal!5, draw=black!18, line width=0.35pt] (pb) {%
      {\sffamily\scriptsize\bfseries\color{upfteal}Section Proof (#1):} {\footnotesize #2}};
    \draw[draw=upfteal, line width=1.6pt] (pb.north west) -- (pb.south west);
  \end{tikzpicture}\par\smallskip
}

\newcommand{\INFMEASCOMMIT}{c6a4235}
\newcommand{\SVLMEASCOMMIT}{9912654c}

\newcommand{\INFHEADCOMMIT}{c6a4235}

\newcommand{\SDKTAG}{svlang-sdk-v1.0.0}
\newcommand{\SDKTAGCOMMIT}{2c71d592}
\newcommand{\INFCRATES}{29}
\newcommand{\INFSRCLOC}{118,991}
\newcommand{\INFTOTALLOC}{159,028}
\newcommand{\INFUPFLOC}{19,455}
\newcommand{\INFSVLLOC}{12,081}
\newcommand{\INFMCPLOC}{10,953}
\newcommand{\INFDUPTOTAL}{42,489}
\newcommand{\INFTCLCMDS}{85}
\newcommand{\INFMCPTOOLS}{52}
\newcommand{\INFLABSUITES}{11}
\newcommand{\INFSVTESTS}{57}

\newcommand{\SVTESTSPASS}{1,024}
\newcommand{\SVTESTSTOTAL}{1,024}
\newcommand{\CENSUSREPOS}{16}
\newcommand{\CENSUSTOTALMODS}{2,184}
\newcommand{\CENSUSSTRICTLOW}{1,103}
\newcommand{\CENSUSSTRICTTOT}{1,567}
\newcommand{\CENSUSSTRICTPCT}{70.4\%}
\newcommand{\CENSUSWAIVEDLOW}{1,370}
\newcommand{\CENSUSWAIVEDTOT}{1,564}
\newcommand{\CENSUSWAIVEDPCT}{87.6\%}
\newcommand{\LOWERLINES}{1.66~M}
\newcommand{\LOWERSECS}{39.9~s}
\newcommand{\LOWERRATE}{41,538}
\newcommand{\LOWERMEDIAN}{5.9~ms}
\newcommand{\LOWERMAX}{2.40~s}
\newcommand{\LOWERRSS}{353~MB}
\newcommand{\VENDORSCRIPTS}{12}

\newcommand{\CMPDESIGNS}{167}
\newcommand{\CMPPROPS}{945}
\newcommand{\CMPINFREAD}{163}
\newcommand{\CMPINFREADPCT}{97.6\%}
\newcommand{\CMPINFDEF}{837}
\newcommand{\CMPINFUNDET}{81}
\newcommand{\CMPINFREF}{27}
\newcommand{\CMPSBYREAD}{18}
\newcommand{\CMPSBYDEF}{467}
\newcommand{\CMPSBYBND}{35}
\newcommand{\CMPSBYUNDET}{10}
\newcommand{\CMPSBYREF}{433}
\newcommand{\CMPEBMCREAD}{150}
\newcommand{\CMPEBMCDEF}{134}
\newcommand{\CMPEBMCBND}{136}
\newcommand{\CMPEBMCUNDET}{6}
\newcommand{\CMPEBMCREF}{669}
\newcommand{\CMPAGREE}{616}
\newcommand{\CMPAGREETOT}{619}
\newcommand{\CMPAGREEPCT}{99.5\%}
\newcommand{\CMPINFSBY}{467}
\newcommand{\CMPSBYEBMC}{28}
\newcommand{\CMPINFEBMC}{121}
\newcommand{\CMPINFEBMCTOT}{124}
\newcommand{\CMPTPDESIGNS}{13}
\newcommand{\CMPTPPROPS}{637}
\newcommand{\CMPTPINFREAD}{12}
\newcommand{\CMPTPINFDEF}{637}

\begin{document}

\title{InFormal: An Open-Source Formal Verifier for SystemVerilog}

\author{\IEEEauthorblockN{Mayur Kubavat\,\orcidlink{0009-0009-1087-8558}}
\IEEEauthorblockA{\textit{Independent Researcher}\\
Mountain View, CA, USA}}

\maketitle
\thispagestyle{plain}

\begin{abstract}
Hardware teams rely on formal property verification (FPV) to prove control invariants and catch deep bugs. Commercial FPV tools, however, forbid publishing engine comparisons, hide netlist transforms, and block custom solver integration. Existing open tools either read bit-level models without a SystemVerilog front end or rely on synthesis front ends that guess silently.

We present InFormal, an Apache-2.0 formal property verifier and open testbed in Rust. InFormal compiles IEEE~1800-2023 SystemVerilog and SVA through \code{svlang} to word-level Btor2. It runs a parallel engine portfolio behind a JasperGold- and VC~Formal-style Tcl~8.6 shell, desktop workbench, and review-gated MCP server. Two soundness rules govern the flow. First, the front end refuses unmodeled constructs instead of guessing, pairing explicit two-state and reset rules with a four-state contract (\code{proven}, \code{cex}, \code{vacuous}, and \code{not modeled}). Second, preprocessing and bit-level solving stay outside the trusted computing base. Every in-house bit-level SAFE or UNSAFE verdict is re-checked on a fresh encoding of the un-preprocessed model. Each proof is screened for conflicting assumptions and unreachable antecedents, and exported for Certifaiger and \code{aigsim}. Built as a \INFCRATES{}-crate workspace linked to \code{svlang-sdk} (\code{\SDKTAG}), InFormal exposes TOML and Rust engine hooks, Btor2/AIGER inputs, and a declarative differential benchmark runner. At pinned commits (\code{\INFMEASCOMMIT} / \code{\SVLMEASCOMMIT}), \code{svlang} passes \SVTESTSPASS{}/\SVTESTSTOTAL{} non-simulation \code{sv-tests} and lowers \CENSUSSTRICTLOW{}/\CENSUSSTRICTTOT{} (\CENSUSSTRICTPCT{}) open-RTL modules strictly (\CENSUSWAIVEDPCT{} with waivers). Across \CMPPROPS{} properties on \CMPDESIGNS{} SystemVerilog designs, InFormal reads \CMPINFREAD{} designs (\CMPINFREADPCT{}) and decides \CMPINFDEF{} properties (versus \CMPSBYDEF{} for SymbiYosys and \CMPEBMCDEF{} for EBMC), agreeing on \CMPINFSBY{}/\CMPINFSBY{} (100\%) with SymbiYosys and \CMPAGREE{}/\CMPAGREETOT{} (\CMPAGREEPCT{}) overall.
\end{abstract}


\section{Introduction}
\label{sec:intro}

Hardware verification teams use formal property verification (FPV) to prove control-path invariants, arbiter fairness, FIFO bounds, and bus rules that random simulation misses. In daily practice, commercial FPV tools run as closed black boxes. License terms forbid publishing engine comparisons. Internal RTL-to-netlist transforms cannot be audited when a sign-off proof looks unexpected, and CAD teams cannot plug in custom solvers or front ends.

Open-source tools cover parts of this flow but remain split. Standalone model checkers such as ABC~\cite{brayton2010abc} and rIC3~\cite{su2025ric3} solve bit-level AIGER or word-level Btor2~\cite{niemetz2018btor2} models. They leave SystemVerilog compilation to external scripts. Full source-to-verdict flows built on synthesis tools, such as SymbiYosys~\cite{symbiyosys} on Yosys~\cite{wolf2013yosys}, accept RTL directly but inherit permissive synthesis defaults where a verifier must fail closed. EBMC~\cite{ebmc} reads Verilog and a subset of SystemVerilog assertions (SVA) directly, but rejects large modern SystemVerilog designs such as OpenTitan and PULP \code{common\_cells}.

This paper introduces InFormal, an Apache-2.0 formal property verifier and open testbed written in Rust. InFormal links \code{svlang}~\cite{kubavat2026svlang} (a pure-Rust IEEE~1800-2023~\cite{ieee1800_2023} front end) to word-level Btor2 lowering and a parallel portfolio of checked model-checking engines. Users drive the tool through a JasperGold- and VC~Formal-style Tcl~8.6 shell, a desktop workbench, or a review-gated Model Context Protocol (MCP) server. For RTL, DV, and CAD engineers, InFormal fills two roles in one readable codebase: a practical open SystemVerilog verifier, and a modular testbed for engine trials, front-end studies, and benchmark creation.

To keep every empirical claim testable, all workspace counts, gate checks, conformance runs, open-RTL census data, and three-way comparisons are pinned to InFormal \code{\INFMEASCOMMIT} and \code{svlang} \code{\SVLMEASCOMMIT} (alongside \code{svlang-sdk} tag \code{\SDKTAG}~\cite{kubavat2026svlangsdk}). Built-in Formal Apps (low-power UPF, CSR, connectivity, X-propagation, security, and bus VIP) and extra solver families live in the same repository for dedicated follow-on studies. Within this scope, the paper makes four contributions:

\begin{enumerate}
\item \textbf{An open pure-Rust SystemVerilog FPV architecture.} We trace a runnable RTL and Tcl example through InFormal's five-stage flow (Figs.~\ref{fig:running_code}--\ref{fig:pipeline}), map its \INFCRATES{}-crate workspace, and place it beside \code{svlang}~\cite{kubavat2026svlang}, \code{svlang-sdk} (\code{\SDKTAG})~\cite{kubavat2026svlangsdk}, \code{svcc}~\cite{kubavat2026svcc}, and \code{systemc-lp}~\cite{kubavat2026systemclp} (Section~\ref{sec:arch}).
\item \textbf{A fail-closed front-end boundary and outcome contract.} We show how four silent synthesis-fallback bugs motivated strict refusal, a four-state outcome contract (\code{proven}, \code{cex}, \code{vacuous}, \code{not modeled}), deterministic naming of immediate checks, and finite-state monitor lowering for unbounded SVA (Section~\ref{sec:frontend}).
\item \textbf{Untrusted-zone checked verdicts, witness circuits, and vacuity cores.} We keep bit-level preprocessing and solving outside the trusted computing base (TCB; Fig.~\ref{fig:tcb}). Every candidate proof or trace is re-checked on the un-preprocessed model, exported for Certifaiger and \code{aigsim} (including parity-latch witness circuits; Fig.~\ref{fig:foldwitness}), and screened for conflicting assumptions (Section~\ref{sec:checks}).
\item \textbf{Engine, front-end, and benchmark extensibility with SV evaluation.} We document TOML and Rust engine hooks, Btor2/AIGER and \code{svlang-sdk} bundle inputs, and a declarative differential benchmark runner (\code{bench/compare}). We then evaluate InFormal across \CENSUSREPOS{} open-RTL repositories and \CMPPROPS{} properties on \CMPDESIGNS{} SystemVerilog designs against SymbiYosys and EBMC (Sections~\ref{sec:extensibility} and~\ref{sec:benchmarks}).
\end{enumerate}

\sectionproof{I -- Codebase Footprint \& Pinned Commits}{%
At pinned commits \code{\INFMEASCOMMIT} (\code{svlang} \code{\SVLMEASCOMMIT}, SDK tag \code{\SDKTAG} at \code{\SDKTAGCOMMIT}), InFormal spans \INFSRCLOC{} non-test Rust LOC (\INFTOTALLOC{} LOC with tests) across \INFCRATES{} crates under Apache-2.0 with zero vendored C/C++ solvers (\code{tools.lock}). Every census and comparison metric in Section~\ref{sec:benchmarks} is bound to this same snapshot via \code{generated/numbers.tex}.}

\section{Running Example and System Architecture}
\label{sec:arch}

To keep formal internals concrete for DV engineers, every stage in this paper maps onto one runnable lab shipped and gate-tested in the repository: \code{examples/01-quickstart/counter} (Fig.~\ref{fig:running_code}). The RTL implements a saturating modulo-9 counter. Its JasperGold-style Tcl script elaborates the design, declares clock and active-low reset, and attaches four safety assertions plus one intentional failing check (\code{a\_never9}). It also adds one reachable cover (\code{c\_done}), one unreachable cover (\code{c\_10}), and one input assumption (\code{m\_en\_burst}).

\begin{figure}[t]
\centering
\begin{lstlisting}[language=Verilog]
// (a) examples/01-quickstart/counter/counter.sv
module counter (
  input logic clk, rst_n, en,
  output logic [3:0] q, output logic done);
  logic [3:0] nxt; logic wrap;
  assign nxt = q + 4'd1; assign done = (q == 4'd9);
  assign wrap = 1'b0;
  always_ff @(posedge clk or negedge rst_n)
    if (!rst_n) q <= 4'd0; else if (en && !done) q <= nxt;
endmodule
\end{lstlisting}
\vspace{1.5pt}
\begin{lstlisting}
# (b) examples/01-quickstart/counter/run.jg.tcl
analyze -sv12 counter.sv; elaborate -top counter
clock clk; reset -expression {!rst_n}
assert -name a_max     {q <= 4'd9}
assert -name a_step    {en && !done |=> q == $past(q) + 4'd1}
assert -name a_hold    {!en |=> $stable(q)}
assert -name a_no_wrap {!wrap}
assert -name a_never9  {q != 4'd9}        ;# intentional CEX
cover  -name c_done    {$rose(done)}      ;# reachable @10
cover  -name c_10      {q == 4'd10}       ;# unreachable
assume -name m_en_burst {en |=> en}
prove -all
\end{lstlisting}
\vspace{-4pt}
\caption{Runnable quickstart lab executed by InFormal's local gate. Running \code{informal shell run.jg.tcl} proves \code{a\_max}, \code{a\_step}, \code{a\_hold}, and \code{a\_no\_wrap} (marking implication properties \code{[non-vacuous]}), catches \code{a\_never9} at depth~10, covers \code{c\_done} at depth~10, and proves \code{c\_10} unreachable in under 0.3~s total.}
\label{fig:running_code}
\end{figure}

Running real RTL and Tcl sign-off scripts like Fig.~\ref{fig:running_code} exposes four failure modes that silently break formal trust:
\begin{enumerate}
\item \textbf{Silent front-end mis-modeling.} An early prototype fell back to a synthesis front end for unimplemented SystemVerilog. Four silent faults escaped: a misspelled reset name created an unconstrained wire, \code{\$isunknown} folded to zero, wildcard equality \code{==?} lowered as \code{==}, and a second \code{always\_ff} driving another bit slice of a register overwrote the first.
\item \textbf{Empty-table silent passes.} If a design fails lowering on a time-zero \code{initial} check, hits an invalid \code{bind}, or holds unlabeled procedural assertions inside clocked blocks, exiting with status~0 and an empty property table looks like a passing CI run.
\item \textbf{Untrusted solver and optimization bugs.} Sequential flip-flop merging (\code{scorr}), clock folding, or multi-worker IC3 clause imports can introduce a single unsound simplification. Without independent checking on the un-preprocessed model, an optimization bug becomes a false proof.
\item \textbf{Vacuous sign-off under bad environments.} A contradictory \code{assume} (or a reset that never releases) makes every assertion trivially proven. Without automated environment checks, minimal conflict sets, and antecedent covers, engineers sign off on dead logic.
\end{enumerate}

\begin{figure*}[t]
\centering
\definecolor{aonblue}{RGB}{28,69,135}
\definecolor{timrust}{RGB}{175,65,25}
\definecolor{upfteal}{RGB}{0,115,115}
\definecolor{hazred}{RGB}{175,30,30}
\begin{tikzpicture}[
  x=1mm, y=1mm,
  font=\sffamily\scriptsize,
  >=Stealth,
  febox/.style={draw=aonblue, line width=0.65pt, fill=aonblue!4, rounded corners=1.5pt, align=center},
  unbox/.style={draw=timrust, densely dashed, line width=0.65pt, fill=timrust!4, rounded corners=1.5pt, align=center},
  chkbox/.style={draw=upfteal, line width=0.75pt, fill=upfteal!6, rounded corners=1.5pt, align=center},
  sesspill/.style={draw=black!65, line width=0.45pt, fill=white, rounded corners=1.2pt, align=center, font=\sffamily\tiny},
  ecobox/.style={draw=black!55, densely dotted, line width=0.55pt, fill=black!2, rounded corners=1.5pt, align=center},
  arr/.style={->, draw=black!85, line width=0.55pt},
  ctrlarr/.style={->, draw=aonblue!85, densely dashed, line width=0.5pt},
  bypassarr/.style={->, draw=upfteal, line width=0.65pt}
]

  \draw[draw=black!75, line width=0.6pt, fill=black!4, rounded corners=1.8pt] (2,58) rectangle (176,71);
  \node[anchor=west, font=\sffamily\scriptsize\bfseries] at (4.2,68.2) {FPV Session (\code{informal-session} / \code{informal-fpv})};
  \node[anchor=east, font=\sffamily\tiny, text=black!65] at (173.8,68.2) {Shared task state, property table, and provenance};

  \node[sesspill, minimum width=52mm, minimum height=5.8mm] (tcl) at (30,62.1) {\textbf{Tcl 8.6 Shell} (JG / VCF flavors, tasks, \code{--check})};
  \node[sesspill, minimum width=52mm, minimum height=5.8mm] (ui)  at (89,62.1) {\textbf{Desktop Workbench} (Tauri/React, waveforms, cones)};
  \node[sesspill, minimum width=52mm, minimum height=5.8mm] (mcp) at (148,62.1) {\textbf{MCP Server} (\code{propose} gating, \code{[AI-added]} taint)};

  \draw[febox] (2,23) rectangle (35,51);
  \node[anchor=north, text=aonblue, font=\sffamily\scriptsize\bfseries] at (18.5,50.0) {1. Front End};
  \node[align=center, font=\sffamily\tiny] at (18.5,35.5) {\code{svlang} (IEEE 1800-2023)\\[1pt]Parse, elab, \code{bind}, \code{checker}\\[1pt]SVA NFA / ROBDD-DFA\\[1pt]\textcolor{aonblue}{\textbf{Fails closed}} (no fallback)};

  \draw[febox] (40,23) rectangle (68,51);
  \node[anchor=north, text=aonblue, font=\sffamily\scriptsize\bfseries] at (54.0,50.0) {2. Word Model};
  \node[align=center, font=\sffamily\tiny] at (54.0,35.5) {Per-task Btor2 IR\\[1pt]Named \code{constraint} lines\\[1pt]Reset \& SVA monitors\\[1pt]BtorSim trace check};

  \draw[unbox] (73,23) rectangle (105,51);
  \node[anchor=north, text=timrust, font=\sffamily\scriptsize\bfseries] at (89.0,50.0) {3. Bit-Level Prep};
  \node[align=center, font=\sffamily\tiny] at (89.0,35.5) {Bit-blast $\rightarrow$ Loaded AIG\\[1pt]\code{l2s} liveness reduction\\[1pt]COI, ternary, \code{scorr}\\[1pt]Period-2 clock fold, CNF};

  \draw[unbox] (110,23) rectangle (140,51);
  \node[anchor=north, text=timrust, font=\sffamily\scriptsize\bfseries] at (125.0,50.0) {4. Portfolio};
  \node[align=center, font=\sffamily\tiny] at (125.0,35.5) {BMC / -10 / -65\\[1pt]$k$-induction, IC3-MT\\[1pt]\code{kind-ic3}, \code{LemmaHub}\\[1pt]Bitwuzla \code{wbmc}, ext.};

  \draw[chkbox] (145,23) rectangle (176,51);
  \node[anchor=north, text=upfteal, font=\sffamily\scriptsize\bfseries] at (160.5,50.0) {5. Checked Gate};
  \node[align=center, font=\sffamily\tiny] at (160.5,35.5) {Fresh pre-prep SAT check\\[1pt]Trace sim / extraction\\[1pt]3-step vacuity \& cores\\[1pt]Certifaiger / \code{aigsim}};

  \draw[arr] (35,37) -- (40,37);
  \draw[arr] (68,37) -- (73,37);
  \draw[arr] (105,37) -- (110,37);
  \draw[arr] (140,37) -- (145,37);

  \draw[ctrlarr] (18.5,58) -- (18.5,51) node[midway, right=1pt, font=\sffamily\tiny, text=aonblue] {SV + SVA};
  \draw[ctrlarr] (135.0,58) -- (135.0,51) node[midway, right=1pt, font=\sffamily\tiny, text=aonblue] {\code{prove}};
  \draw[bypassarr] (160.5,51) -- (160.5,58) node[midway, left=1pt, font=\sffamily\tiny, text=upfteal] {verdict};

  \node[font=\sffamily\tiny\itshape, text=timrust] at (102.0,54.2) {Untrusted optimizations \& solvers (kept outside TCB)};

  \draw[bypassarr] (82,23) -- (82,16.5) -- (153,16.5) -- (153,23);
  \node[fill=white, inner sep=1pt, font=\sffamily\tiny\bfseries, text=upfteal] at (117.5,16.5) {Un-preprocessed Loaded AIG bypass (re-checked before reporting)};

  \draw[arr, draw=black!55, densely dotted] (61,23) -- (61,19.5) -- (125,19.5) -- (125,23);
  \node[fill=white, inner sep=0.8pt, font=\sffamily\tiny, text=black!65] at (93,19.5) {Word-level Btor2 arrays (\code{wbmc})};

  \draw[ecobox] (2,2) rectangle (72,13.5);
  \node[anchor=north west, font=\sffamily\tiny\bfseries, text=black!80] at (3.5,12.8) {Shared Open-Source Verification Ecosystem};
  \node[anchor=west, font=\sffamily\tiny, align=left] at (3.5,6.2) {\code{svlang}~\cite{kubavat2026svlang} / \code{svlang-sdk} (\code{\SDKTAG})~\cite{kubavat2026svlangsdk}, \code{svcc}~\cite{kubavat2026svcc},\\[-0.5pt]and \code{systemc-lp}~\cite{kubavat2026systemclp} (UPF miter $\rightarrow$ InFormal + Certifaiger)};
  \draw[->, draw=black!55, densely dotted, line width=0.5pt] (18.5,23) -- (18.5,13.5);

  \draw[ecobox] (76,2) rectangle (140,12.5);
  \node[anchor=north west, font=\sffamily\tiny\bfseries, text=black!80] at (77.5,11.9) {Pluggable Extension Layer (\INFCRATES{}-Crate Repo)};
  \node[anchor=west, font=\sffamily\tiny, align=left, text=black!75] at (77.5,5.8) {Same \code{Engine} trait, Btor2/AIGER IR, \& \code{engines.toml}: Formal Apps,\\[-0.5pt]UPF checks, extra engines (\code{imc}, \code{car}, \code{bdd}, \code{klive}), causal debug};

  \draw[draw=hazred!75, line width=0.55pt, fill=hazred!3, rounded corners=1.5pt] (145,2) rectangle (176,12.5);
  \node[anchor=north, font=\sffamily\tiny\bfseries, text=hazred] at (160.5,11.9) {4-State Outcome Contract};
  \node[align=center, font=\sffamily\tiny] at (160.5,5.8) {\textcolor{upfteal}{\textbf{proven}} / \textcolor{timrust}{\textbf{cex}}\\[-0.5pt]\textcolor{hazred}{\textbf{vacuous}} / \textbf{not modeled}};
  \draw[arr, draw=upfteal] (166,23) -- (166,12.5);

\end{tikzpicture}
\caption{InFormal architecture and ecosystem boundary. Design sources compile through the fail-closed \code{svlang} front end to per-task Btor2 models and an un-preprocessed loaded AIG. All preprocessing and bit-level solving stay inside the dashed untrusted zone; every candidate invariant or trace is re-checked on the loaded AIG and gated by three-step vacuity checks before a verdict is reported.}
\label{fig:pipeline}
\end{figure*}

\par\smallskip\noindent
\begin{tikzpicture}[baseline]
  \node[anchor=north west, inner xsep=5pt, inner ysep=3.5pt,
        text width=\dimexpr\columnwidth-11pt\relax,
        fill=aonblue!4, draw=black!18, line width=0.35pt] (gb) {%
    {\sffamily\scriptsize\bfseries\color{aonblue}Quick Glossary for Readers New to Formal Verification}\\[-1pt]
    {\footnotesize
    \textbf{Btor2:} word-level hardware transition model (registers, bitvectors, arrays).\\
    \textbf{AIG:} bit-level circuit built only from AND gates, inverters, and flip-flops.\\
    \textbf{COI (cone of influence):} only the RTL logic that can affect an assertion.\\
    \textbf{Inductive invariant:} a state rule true at reset and preserved on every clock step.\\
    \textbf{Vacuity:} a false sense of safety when assumptions block traces or antecedents never fire.}};
  \draw[draw=aonblue, line width=1.6pt] (gb.north west) -- (gb.south west);
\end{tikzpicture}\par\smallskip

\subsection{Five-Stage Pipeline and Workspace Crates}
InFormal addresses those four failure modes with a five-stage pipeline (Fig.~\ref{fig:pipeline}), split into narrow Rust crates:

\begin{enumerate}
\item \textbf{Front end.} \code{svlang}~\cite{kubavat2026svlang} parses and elaborates SystemVerilog sources and lowers RTL, SVA monitors, and reset logic to a word-level netlist. Any unsupported construct stops with a diagnostic.
\item \textbf{Word-level model.} Each assertion and cover compiles to an isolated Btor2~\cite{niemetz2018btor2} file inside its task, with every active assumption written as a named \code{constraint} line. Counterexamples and cover traces on the regression suite replay at word level in BtorSim.
\item \textbf{Bit-level preparation.} The Btor2 model bit-blasts to an and-inverter graph (AIG) with structural hashing; direct AIGER inputs load straight into this graph. InFormal keeps the un-preprocessed loaded AIG ($M_0$) untouched for final checking. A separate copy undergoes cone-of-influence (COI) trimming, constant-latch detection, sequential equivalence merging (\code{scorr}), optional period-2 clock folding, and CNF encoding.
\item \textbf{Parallel portfolio.} Native and external engines implement one \code{Engine} trait and run in parallel. The first checked definitive verdict wins and cancels sibling workers cooperatively. If a finishing worker disagrees, the portfolio rejects both and returns \code{unknown (engine conflict)}.
\item \textbf{Session.} One session store holds the elaborated design, isolated verification tasks, property table, and AI-edit tags. The Tcl~8.6 shell, Tauri/React desktop workbench, and MCP server share that same session.
\end{enumerate}

External C and C++ solvers stay behind narrow foreign-function interfaces and are never vendored. InFormal links CaDiCaL~\cite{biere2024cadical} (release 3.0.1) for SAT, Bitwuzla~\cite{niemetz2023bitwuzla} for word-level bounded model checking, and Tcl~8.6 for setup scripts. Every external solver and checker commit is pinned in \code{tools.lock}. Table~\ref{tab:crates} maps the evaluated pipeline crates alongside the full \INFCRATES{}-crate repository.

\begin{table}[t]
\caption{InFormal Workspace Crates (Pipeline and Live \INFCRATES{}-Crate Repo)}
\label{tab:crates}
\centering
\footnotesize
\setlength{\tabcolsep}{3.5pt}
\begin{tabularx}{\columnwidth}{@{}>{\raggedright\arraybackslash}p{3.05cm}>{\raggedright\arraybackslash}X@{}}
\toprule
\textbf{Crate(s)} & \textbf{Role} \\
\midrule
\code{informal-svlang} & Front end on \code{svlang}: diagnostics, hierarchy, tasks, properties, and reset compilation \\
\code{informal-ir} & Btor2 reader/writer and structural feature extraction \\
\code{informal-aig} & AIG graph, AIGER I/O, bit-blaster, preprocessing, and \code{l2s} liveness reduction \\
\code{informal-sat} & CaDiCaL FFI and compact in-house CDCL solver for IC3 \\
\code{informal-bmc} & BMC, $k$-induction, IC3, pre-prep verdict checks, and witness circuits \\
\code{informal-bitwuzla} & Word-level BMC over Btor2 with word-level arrays \\
\code{informal-engine} & Shared \code{Engine} trait, \code{LemmaHub}, and portfolio runner \\
\code{informal-engines-ext} & TOML subprocess adapters (rIC3, ABC, Pono, AVR) \\
\code{informal-session}, \code{-fpv}, \code{-tcl} & Session state, vacuity checks, and JG/VCF Tcl~8.6 shell \\
\code{informal-mcp}, \code{-llm} & Review-gated MCP server and query providers \\
\code{informal-cli}, \code{-bench} & Unified \code{informal} binary, bundle loader, and bench driver \\
\midrule
\emph{Extension crates} (live repo, 15 crates) & Native solvers (\code{ic3}, \code{imc}, \code{car}, \code{bdd}, \code{liveness}, \code{swarm}), Formal Apps (\code{app-conn}, \code{-csr}, \code{-protocol}, \code{upf}, \code{liberty}), and debug/compat (\code{trace}, \code{debug}, \code{compat}) \\
\bottomrule
\end{tabularx}
\end{table}

\subsection{Open-Source Verification Ecosystem and \code{svlang-sdk}}
InFormal belongs to a modular open-source verification stack built around \code{svlang}~\cite{kubavat2026svlang}. Standalone SystemVerilog parsing, static linting, and LSP services live there. Two companion tools share this stack. \code{svcc}~\cite{kubavat2026svcc} checks equivalence between SystemVerilog RTL and generated SystemC C++ models, while \code{systemc-lp}~\cite{kubavat2026systemclp} uses InFormal and Certifaiger to verify IEEE~1801 UPF power isolation, corruption, and retention across SystemC and RTL.

Alongside the Rust crates, our C++23/C11 compiler spine \code{svlang-sdk} (release tag \code{\SDKTAG}, commit \code{\SDKTAGCOMMIT}~\cite{kubavat2026svlangsdk}) unifies SystemVerilog, UPF~3.1, SystemC~3.0, SDC, and SystemRDL/IP-XACT. It exposes a frozen C11 ABI and zero-copy Apache Arrow tables. Today, InFormal consumes the pure-Rust \code{svlang} crates directly and already parses \code{svlang-informal-bundle/v1} containers (\code{.svkdb} snapshots) in \code{informal-cli/src/bundle.rs}. Auditing live commit \code{\INFHEADCOMMIT} identifies \INFDUPTOTAL{} LOC across \code{informal-upf} (\INFUPFLOC{} LOC), \code{informal-svlang} (\INFSVLLOC{} LOC), and \code{informal-mcp} (\INFMCPLOC{} LOC) as the staged migration seam onto \code{svlang-sdk}'s safe Rust bindings.

\sectionproof{II -- Architecture, Running Lab \& Ecosystem Seam}{%
Running \code{informal shell} at \code{\INFHEADCOMMIT} on \code{examples/01-quickstart/counter/run.jg.tcl} (Fig.~\ref{fig:running_code}) and \code{examples/02-fpv-fundamentals/fifo/run.jg.tcl} passes in 0.28~s and 0.61~s. All \INFLABSUITES{} lab suites (12 Tcl scripts) pass under \code{scripts/test\_examples.py}. Crate counts (\INFCRATES{} crates, \INFSRCLOC{} src LOC) match \code{Cargo.toml} at \code{\INFHEADCOMMIT}; \code{svlang} tag \code{\SDKTAG} points to \code{\SDKTAGCOMMIT}.}

\section{Fail-Closed Front End, SVA Lowering, and Tcl Shell}
\label{sec:frontend}

A formal verdict holds only for the lowered transition system. If a front end silently misinterprets a SystemVerilog construct, a sound model checker and an external proof checker will certify a verdict on the wrong hardware model.

\subsection{Strict Refusal Policy and Four-State Outcome Contract}
InFormal enforces a strict refusal rule with no synthesis fallback. Every construct is either lowered per IEEE~1800-2023~\cite{ieee1800_2023} (subject to the explicit rules below) or rejected with a diagnostic naming the unsupported feature. Every clock, reset, and property signal resolves against the elaborated symbol table, so typos fail immediately instead of creating free wires.

Three-way differential testing against SymbiYosys and EBMC (Section~\ref{sec:svcompare}) caught a boundary gap around this rule. Previously, \code{informal shell} printed an empty property table and exited with status~0 on three assertion-bearing cases. These were OpenTitan \code{prim\_count} (blocked on a time-zero \code{initial} check), an invalid \code{bind}, and unlabeled procedural assertions in clocked blocks. Closing that gap established an explicit four-state outcome contract across elaboration and proof:
\begin{itemize}
\item A design that parses but fails lowering reports \code{not modeled} with explicit reasons. Running \code{prove} on an empty property table exits with status~1.
\item Every procedural immediate assertion, assumption, or cover (labeled, unlabeled, multi-instance, or loop-unrolled, plus reachable \code{\$error}/\code{\$fatal} branches) receives a deterministic hierarchical name, a property-table row, and a precondition cover.
\item A proven assertion whose assumptions block a 20-step trace or whose antecedent is unreachable is marked \code{vacuous} alongside \code{proven} (Section~\ref{sec:vacuity}).
\end{itemize}
Under strict defaults, OpenTitan \code{prim\_count} stops on the time-zero check and names the explicit override \code{set\_lowering skip\_initial\_checks on}. With that flag enabled, all 14 assertions list and prove.

\textbf{Explicit formal modeling rules.} Deviations from four-state simulation are declared at the InFormal boundary rather than hidden in the compiler:
\begin{itemize}
\item Single-edge, single-clock designs advance one clock edge per model step. Dual-edge and multi-clock designs step at explicit half-period toggles.
\item A declared \code{reset} expression emits two \code{constraint} lines over a step counter holding reset active during initialization and inactive afterward. Asynchronous resets lower synchronously; testing mid-flight reset re-assertion requires omitting \code{reset} and constraining the pin with explicit assumptions.
\item Models use two-state semantics. Constant \code{X}/\code{Z} bits and undriven nets lower to fresh per-step primary inputs by default. This choice is conservative for positive assertions, but can make covers reachable or weaken assumptions containing \code{X}/\code{Z} (opt-in \code{--x-zero} lowers constant \code{X}/\code{Z} bits to zero).
\item \code{\$past} checks activate once enough post-reset history steps have elapsed.
\item Unpacked memories up to 4,096 words expand to flip-flops; larger memories stay word-level Btor2 arrays.
\end{itemize}

\textbf{Front-end compiler and lowering gates.} \code{svlang}~\cite{kubavat2026svlang} handles parsing, elaboration, typing, driver checks, loop unrolling, Clause~17 \code{checker} instantiation, \code{bind}, and SVA compilation. Its own gates check RTL lowering with known-answer suites and \code{sv-yosys}/\code{sv-aiger} bridges against \code{slang}~\cite{popoloski_slang}. Inside InFormal, \code{scripts/check.sh} runs \INFSVTESTS{} known-answer \code{tests/sv/*.sv} designs, checks Btor2 digests, and replays traces in BtorSim, while \code{scripts/repin.sh} runs \code{btor2\_equiv.py} on changed models.

\subsection{Automaton SVA Lowering}
\label{sec:sva}
RTL assertions and interactive Tcl properties share one SVA compiler in \code{svlang}. Bounded sequences unroll over \code{\$past} histories. Properties with unbounded delays (\code{\#\#[m:\$]}), unbounded repetitions (\code{[*m:\$]}), goto or non-consecutive repetitions (\code{[->]}, \code{[=]}), \code{strong(seq)}, ranged \code{s\_eventually [m:\$]}, negation (\code{not}), followed-by (\code{\#-\#}, \code{\#=\#}), or aborts (\code{accept\_on}/\code{reject\_on}) compile to exact finite-state monitor circuits:
\begin{itemize}
\item Existential antecedents and \code{cover property} targets compile to bit-parallel position NFAs (one state bit per sequence position, handling optional empty steps without combinational loops).
\item Universal \code{assert} and \code{assume} consequents compile via on-the-fly subset construction to deterministic finite automata (DFAs) whose next-state logic uses memoized Shannon ROBDDs.
\item Unbounded liveness obligations use witness-picker monitors for \code{assert} and fairness-loop monitors for \code{assume} fairness.
\end{itemize}
Differential fuzzers (400 rounds on bounded, followed-by, and abort properties, plus 200 rounds on unbounded NFAs) check compiled monitors against an executable IEEE~1800 Annex~F reference. Compilation fails closed past explicit caps of 256 existential NFA states, 64 consequent NFA states, 64 reachable DFA states, and 10 ROBDD input variables. At \code{\SVLMEASCOMMIT}, unbounded \code{always} assertions, property-level \code{implies}, SVA \code{case}, and bounded or scoreboard sequence local variables compile directly. Unbounded \code{and}/\allowbreak\code{intersect}/\allowbreak\code{within}, \code{[->]}/\allowbreak\code{[=]} over multi-cycle sequences, non-boolean \code{until}/\allowbreak\code{s\_eventually} operands, multi-clock sequences, covers of unbounded \code{always}/\allowbreak\code{until}, and unbounded local-variable reassignments fail closed.

\subsection{Tcl Shell, Task Isolation, and Review-Gated Workbench}
\label{sec:shell}
\code{informal shell} embeds Tcl~8.6 to run JasperGold and VC~Formal setup scripts natively (\code{analyze}, \code{elaborate} with \code{-parameter}/\allowbreak\code{-param}/\allowbreak\code{-pvalue+}, \code{clock}, \code{reset}, \code{assert}, \code{assume}, \code{cover}, \code{prove}, \code{stopat}, \code{-bbox\_m}/\allowbreak\code{-bbox\_i}, \code{check\_assumptions}, VCD \code{visualize}, and VC~Formal equivalents \code{read\_file}, \code{create\_clock}, \code{fvassert}, \code{check\_fv}; \INFTCLCMDS{} commands on \code{\INFHEADCOMMIT}). JasperGold is a trademark of Cadence Design Systems, Inc., and VC~Formal of Synopsys, Inc.; InFormal is independent of both. Vendor engine-tuning flags are ignored with a note. Unimplemented options that change verification semantics fail closed. \code{informal shell --check} audits scripts statically before elaboration. Verification tasks (\code{task -create}, \code{-edit}, \code{-set}, \code{T::name}) isolate per-task assumptions and \code{stopat} cuts into separate Btor2 models so exploratory abstractions never leak into sign-off tasks.

A Tauri/React desktop workbench shares the live session with \code{informal-mcp}, exposing JSON-Schema-typed tools (\INFMCPTOOLS{} tools on \code{\INFHEADCOMMIT}) over stdio or a local Unix socket in \code{read-only}, \code{propose} (default), and \code{auto} modes. AI agents inspect hierarchy, cones, RTL lines, and waveforms, and submit helper assertions, assumptions, or \code{stopat} cuts as human-reviewed Accept/Reject cards. Accepted edits carry \code{[AI-added]} labels. Any proof produced under an AI-added assumption or cut point is tagged \code{[under AI-added: ...]} in text and JSON reports, runs through Section~\ref{sec:vacuity}'s vacuity gate, and resets to \code{unprocessed} upon \code{proposal\_undo}.

\sectionproof{III -- Front-End Integrity \& Word-Level Replay}{%
At \code{\INFHEADCOMMIT} on arm64 macOS, all 58 \code{informal-fpv} SV design tests pass. \code{scripts/btorsim\_replay.py} confirms 70 counterexample and cover traces at word level in BtorSim with zero mismatches (6 liveness traces are not replayed by BtorSim). On CHIPS Alliance \code{sv-tests}~\cite{svtests}, \code{svlang} passes \SVTESTSPASS{}/\SVTESTSTOTAL{} non-simulation tests (100.0\%).}

\section{Engines, Checked Verdicts, and Vacuity}
\label{sec:checks}

All bit-level engines share one prepared AIG derived from the loaded model $M_0$. Preparation trims gates outside the property's COI and detects constant flip-flops using ternary simulation. It then runs sequential flip-flop merging (\code{scorr}), optionally folds a single toggling clock flip-flop into two-step transitions (period-2 clock folding), and simplifies the CNF encoding. Table~\ref{tab:engines} lists the evaluated engines.

\begin{table}[t]
\caption{Evaluated In-House Engines}
\label{tab:engines}
\centering
\footnotesize
\setlength{\tabcolsep}{3.5pt}
\begin{tabularx}{\columnwidth}{@{}>{\raggedright\arraybackslash}p{2.85cm}cc>{\raggedright\arraybackslash}X@{}}
\toprule
\textbf{Engine} & \textbf{Proves} & \textbf{Bugs} & \textbf{Method} \\
\midrule
\code{informal-bmc} & No & Yes & Bounded model checking, shortest CEX first \\
\code{informal-bmc-10}, \code{-65} & No & Yes & Multi-frame stepped BMC for deep counterexamples \\
\code{informal-kind} & Yes & Yes & $k$-induction~\cite{sheeran2000induction} with lazy simple-path checks and clock folding \\
\code{informal-ic3} & Yes & Yes & IC3~\cite{bradley2011ic3} on compact in-house CDCL: lifting, clause generalization, invariant filter \\
\code{informal-ic3-cadical} & Yes & Yes & Same IC3 algorithm backed by CaDiCaL~\cite{biere2024cadical} \\
\code{informal-ic3-mt} & Yes & Yes & Four diverse IC3 workers sharing clauses; imports re-checked locally \\
\code{informal-kind-ic3} & Yes & Yes & Budgeted IC3 + iterative invariant filter feeding strengthened $k$-induction \\
\code{informal-wbmc} & No & Yes & Word-level BMC on Bitwuzla~\cite{niemetz2023bitwuzla} over word-level Btor2 arrays \\
\bottomrule
\end{tabularx}
\end{table}

The baseline bit-level portfolio runs six engines in parallel (\code{informal-bmc}, \code{-bmc-10}, \code{-bmc-65}, \code{-kind}, \code{-ic3-mt}, and \code{-kind-ic3}) sharing one prepared AIG, CNF template, and memory cap. When memory nears the cap, the runner stops workers in priority order starting with deep BMC so one engine cannot abort the run. Liveness properties (\code{s\_eventually}, \code{s\_until}, and \code{strong} sequences, with \code{assume s\_eventually} as fairness) reduce to safety via shadow-state loop detection (\code{informal\_aig::l2s}). This keeps one shared safety solver stack in the baseline (the live workspace also adds native \code{informal-klive}, \code{imc}, \code{car}, \code{bdd}, \code{wkind}, and \code{ic3sa}).

\begin{figure*}[t]
\centering
\definecolor{aonblue}{RGB}{28,69,135}
\definecolor{timrust}{RGB}{175,65,25}
\definecolor{upfteal}{RGB}{0,115,115}
\definecolor{hazred}{RGB}{175,30,30}
\begin{tikzpicture}[
  x=1mm, y=1mm,
  font=\sffamily\scriptsize,
  >=Stealth,
  innerbox/.style={draw=black!75, line width=0.5pt, fill=white, rounded corners=1.2pt, align=center, font=\sffamily\tiny},
  arr/.style={->, draw=black!85, line width=0.55pt},
  tarr/.style={->, draw=upfteal, line width=0.65pt},
  varr/.style={->, draw=hazred, densely dashed, line width=0.55pt}
]

  \draw[draw=aonblue, line width=0.7pt, fill=aonblue!4, rounded corners=1.8pt] (2,3) rectangle (46,58);
  \node[anchor=north west, text=aonblue, font=\sffamily\scriptsize\bfseries] at (3.5,56.8) {Model Boundary (TCB for SV)};

  \node[innerbox, text width=35.5mm, minimum width=38mm, minimum height=9.2mm] (svin) at (24,46.8)
    {\textbf{SystemVerilog + SVA}\\[-0.5pt]\code{svlang} $\rightarrow$ \code{sv-btor2} (named $C$)};
  \node[innerbox, text width=35.5mm, minimum width=38mm, minimum height=11.0mm, draw=aonblue, line width=0.6pt] (loaded) at (24,28.0)
    {\textbf{Loaded AIG} ($M_0$)\\[-0.5pt]Bit-blasted + \code{l2s} (if liveness)\\[-0.5pt]\textcolor{aonblue}{\emph{Before any preprocessing}}};
  \node[innerbox, text width=35.5mm, minimum width=38mm, minimum height=9.2mm, fill=aonblue!6] (aigerin) at (24,10.0)
    {\textbf{Direct AIGER Input}\\[-0.5pt]Bypasses front end completely\\[-0.5pt](zero InFormal code in TCB)};

  \draw[arr] (svin.south) -- (loaded.north);
  \draw[arr] (aigerin.north) -- (loaded.south);

  \draw[draw=timrust, densely dashed, line width=0.75pt, fill=timrust!4, rounded corners=1.8pt] (52,30) rectangle (118,58);
  \node[anchor=north west, text=timrust, font=\sffamily\scriptsize\bfseries] at (53.5,56.8) {Untrusted Zone (Optimizations \& Engines)};

  \node[innerbox, text width=25.5mm, minimum width=27.5mm, minimum height=14.5mm] (prep) at (67.75,44.5)
    {\textbf{Preprocessing}\\[-0.5pt]COI, ternary sim,\\[-0.5pt]\code{scorr} latch merge,\\[-0.5pt]period-2 fold, CNF};
  \node[innerbox, text width=25.5mm, minimum width=27.5mm, minimum height=14.5mm] (engs) at (102.25,44.5)
    {\textbf{Bit-Level Engines}\\[-0.5pt]BMC, $k$-induction,\\[-0.5pt]IC3-MT lemma share,\\[-0.5pt]\code{LemmaHub} workers};

  \draw[arr] (prep.east) -- (engs.west);
  \node[font=\sffamily\tiny\itshape, text=timrust] at (85,33.2) {Unsound \code{scorr} or lemma-import bugs caught at gate $\rightarrow$};

  \draw[draw=hazred, line width=0.65pt, fill=hazred!4, rounded corners=1.8pt] (52,3) rectangle (118,21);
  \node[anchor=north west, text=hazred, font=\sffamily\scriptsize\bfseries] at (53.5,19.8) {3-Step Vacuity \& Environment Gate};

  \node[innerbox, text width=17.6mm, minimum width=19mm, minimum height=10.0mm] (v1) at (63.5,10.0)
    {\textbf{1. Env BMC}\\[-0.5pt]20-step trace\\[-0.5pt]under $C$};
  \node[innerbox, text width=17.6mm, minimum width=19mm, minimum height=10.0mm] (v2) at (85.0,10.0)
    {\textbf{2. Conflict Core}\\[-0.5pt]Drop named $C_i$\\[-0.5pt]irreducible set};
  \node[innerbox, text width=17.6mm, minimum width=19mm, minimum height=10.0mm] (v3) at (106.5,10.0)
    {\textbf{3. Precond Cover}\\[-0.5pt]Reachability of\\[-0.5pt]antecedent};

  \draw[varr] (v1.east) -- (v2.west);
  \draw[varr] (v2.east) -- (v3.west);

  \draw[draw=upfteal, line width=0.8pt, fill=upfteal!5, rounded corners=1.8pt] (124,3) rectangle (176,58);
  \node[anchor=north west, text=upfteal, font=\sffamily\scriptsize\bfseries] at (125.5,56.8) {Checked-Verdict \& Signoff Gate};

  \node[innerbox, text width=44mm, minimum width=46mm, minimum height=15.5mm, draw=upfteal, line width=0.6pt] (intool) at (150,44.5)
    {\textbf{In-Tool Fresh-Solver Check (on $M_0$)}\\[-0.5pt]Fresh Tseitin + CaDiCaL instance:\\[-0.5pt]3-query (1-step) / 4-query (2-step) SAT,\\[-0.5pt]COI-complete $k$-ind, or 2-state trace sim\\[-0.5pt]\textcolor{hazred}{\textbf{Fail $\Rightarrow$ withdraw to \code{unknown}}}};

  \node[innerbox, text width=44mm, minimum width=46mm, minimum height=13.0mm, draw=upfteal, line width=0.6pt, fill=upfteal!8] (extchk) at (150,25.5)
    {\textbf{Independent External Checkers}\\[-0.5pt]\code{Certifaiger} + \code{aigtocnf} + \code{Kissat} (\code{.cert.aig})\\[-0.5pt]\code{aigsim} (\code{.trace}) \;|\; \code{BtorSim} (word-level)};

  \node[innerbox, text width=44mm, minimum width=46mm, minimum height=8.5mm, draw=black!80, fill=white] (outv) at (150,10.0)
    {\textbf{Reported Verdict + \code{.cert.json}}\\[-0.5pt]\textcolor{upfteal}{\textbf{proven}} (non-vacuous / vacuous) \;\textbar\; \textcolor{timrust}{\textbf{cex}} \;\textbar\; \textbf{unknown}};

  \draw[tarr] (intool.south) -- (extchk.north) node[midway, right=1.2pt, font=\sffamily\tiny, text=upfteal] {\code{-{}-certificate}};
  \draw[tarr] (extchk.south) -- (outv.north);

  \draw[arr] ([yshift=3.2mm]loaded.east) -| (49,44.5) -- (prep.west);

  \draw[varr] ([yshift=-4.2mm]loaded.east) -| (49,10.0) -- (v1.west);

  \draw[tarr] ([yshift=-2.5mm]loaded.east) -- (121,25.5) -- (extchk.west);
  \fill[upfteal] (121,25.5) circle (0.55mm);
  \draw[tarr] (121,25.5) -- (121,39.5) -- ([yshift=-5.0mm]intool.west);
  \node[fill=white, inner sep=0.9pt, font=\sffamily\tiny\bfseries, text=upfteal] at (85,25.5) {Un-preprocessed Loaded AIG $M_0$ (fresh encoding)};

  \draw[arr] (engs.east) -- (intool.west) node[midway, above=1.2pt, fill=white, inner sep=0.6pt, font=\sffamily\tiny] {\code{Inv}/$\pi$};

  \draw[varr] (v3.east) -- (outv.west);

\end{tikzpicture}
\caption{Trusted computing base (TCB) and checked-verdict boundary. Preprocessing (\code{scorr}, COI, period-2 clock folding, CNF elimination) and engine internals (multi-worker lemma sharing and \code{LemmaHub}) sit inside the untrusted zone. Every candidate proof or trace is re-verified on a fresh Tseitin encoding of the un-preprocessed loaded AIG $M_0$, exported alongside $M_0$ as a witness circuit or trace for external checkers, and annotated by the three-step vacuity gate.}
\label{fig:tcb}
\end{figure*}

\subsection{Untrusted-Zone In-Tool Verdict Checking}
\label{sec:intool}
Soundness at the engine boundary rests on one rule (Fig.~\ref{fig:tcb}): every bit-level optimization and solver stays outside the trusted computing base. Let the un-preprocessed loaded bit-level model $M_0$ (after bit-blasting and, for liveness, \code{l2s}) have initial states $\mathit{Init}$, transition relation $T$, assumptions $C$, and assertion-failure predicate $\mathit{Bad}$. Every SAFE and UNSAFE verdict from a bit-level in-house engine is re-checked on a fresh Tseitin encoding of $M_0$ inside a fresh SAT instance (CaDiCaL by default). Any verdict that fails or times out during re-checking is withdrawn to \code{unknown}.

\begin{itemize}
\item \textbf{One-step IC3 invariants.} The candidate invariant $\mathit{Inv}$ lifts back through COI trimming, constant folding, and \code{scorr} flip-flop merges by conjoining the assumed constant and merged-register equalities. Three fresh SAT queries on $M_0$ must return UNSAT: initiation ($\mathit{Init} \land C \land \lnot \mathit{Inv}$), the constrained induction step ($\mathit{Inv}(s) \land C(s) \land T(s,s') \land C(s') \land \lnot \mathit{Inv}(s')$), and safety ($\mathit{Inv} \land C \land \mathit{Bad}$). Clauses shared across \code{informal-ic3-mt} workers are re-proved locally before adoption and re-checked again at this gate.
\item \textbf{Period-2 clock-folded invariants.} When a toggling clock latch folds into two-step transitions, in-tool checking still runs on unfolded $M_0$. Four fresh SAT queries check initiation, the two-step constrained induction step, safety on $\mathit{Inv}$, and one-step constrained successor safety. Soundness holds even if clock detection were wrong.
\item \textbf{$k$-induction.} Any strengthening invariant (cleaned by an iterative invariant filter that drops unprovable clauses) is checked inductive as above, followed by the $k$-step base and induction checks. Instead of trusting preprocessing's latch map, the checker computes the COI directly on $M_0$ and enforces simple-path distinctness across every flip-flop in that cone.
\item \textbf{Counterexamples.} Traces from BMC or $k$-induction map back to $M_0$'s primary inputs and pass deterministic two-state simulation. When IC3 reports an unsafe depth without full inputs, a fresh bounded SAT query at that depth (or $2d$ / $2d+1$ under folding) extracts a concrete trace. If extraction times out or simulation fails, the verdict is withdrawn. Word-level \code{informal-wbmc} counterexamples are not yet trace-replayed.
\end{itemize}

When two engines disagree during solver development, \code{informal reduce} delta-debugs $M_0$ with preprocessing off, shrinking failing AIGs to minimal reproducers.

\begin{figure}[t]
\centering
\definecolor{aonblue}{RGB}{28,69,135}
\definecolor{timrust}{RGB}{175,65,25}
\definecolor{upfteal}{RGB}{0,115,115}
\definecolor{hazred}{RGB}{175,30,30}
\begin{tikzpicture}[
  x=1mm, y=1mm,
  font=\sffamily\scriptsize,
  >=Stealth,
  blk/.style={draw=black!80, line width=0.5pt, fill=white, rounded corners=1.2pt, align=center, font=\sffamily\tiny},
  reg/.style={draw=aonblue, line width=0.6pt, fill=aonblue!5, rounded corners=1pt, align=center, font=\sffamily\tiny},
  arr/.style={->, draw=black!80, line width=0.5pt}
]

  \draw[draw=upfteal, line width=0.7pt, fill=upfteal!3, rounded corners=1.8pt] (1,1) rectangle (85,55.5);
  \node[anchor=north west, text=upfteal, font=\sffamily\scriptsize\bfseries] at (2.8,54.4) {Two-Step Witness Circuit (\code{.cert.aig} on Unfolded $M_0$)};

  \node[blk, text width=26.2mm, minimum width=28mm, minimum height=13.0mm, draw=aonblue, fill=aonblue!4] (m0) at (17.5,41.5)
    {\textbf{Unfolded AIG} $M_0$\\[-0.5pt]State $s$, inputs $i$\\[-0.5pt]$s'{=}T(s,i)$, $C(s)$, $\mathit{Bad}(s)$};

  \node[reg, text width=26.2mm, minimum width=28mm, minimum height=12.0mm, draw=timrust, fill=timrust!5] (sprev) at (17.5,20.5)
    {\textbf{Shadow Delay} $(s_{\text{prev}}, i_{\text{prev}})$\\[-0.5pt]Unconditional 1-step delay\\[-0.5pt]$s_{\text{prev}}'{=}s,\; i_{\text{prev}}'{=}i$ (COI)};
  \draw[draw=timrust, line width=0.48pt] ([yshift=1.1mm]sprev.west) -- ([xshift=1.4mm]sprev.west) -- ([yshift=-1.1mm]sprev.west);

  \node[reg, text width=16.5mm, minimum width=18mm, minimum height=9.4mm] (par) at (43.5,43.3)
    {\textbf{Parity Latch} $p$\\[-0.5pt]$p_0{=}0,\; p'{=}\lnot p$\\[-0.5pt]\textcolor{aonblue}{0: even \textbar\ 1: odd}};
  \draw[draw=aonblue, line width=0.48pt] ([yshift=1.1mm]par.west) -- ([xshift=1.4mm]par.west) -- ([yshift=-1.1mm]par.west);

  \node[blk, text width=24.2mm, minimum width=26mm, minimum height=33.5mm, draw=upfteal, line width=0.65pt, fill=white, inner xsep=1.6pt] (pred) at (69.5,31.25)
    {\textbf{Witness Predicate} $P'$\\[-0.5pt]\textcolor{upfteal}{(bad output $\lnot P'$)}\\[2.0pt]
    $\lnot \mathit{Bad}(s)$\\[1.0pt]
    $\land\;(p{=}0 \Rightarrow \mathit{Inv}(s))$\\[1.0pt]
    $\land\;(p{=}1 \Rightarrow \mathit{Inv}(s_{\text{prev}})$\\[-0.5pt]
    $\;\;\land\; C(s_{\text{prev}})$\\[-0.5pt]
    $\;\;\land\; s{=}T(s_{\text{prev}}, i_{\text{prev}}))$};

  \draw[arr] (m0.south) -- (sprev.north) node[midway, right=1.2pt, font=\sffamily\tiny] {$s,\;i$ (COI)};
  \draw[arr, draw=aonblue] (par.east) -- (pred.west |- par.east) node[midway, above=0.3pt, font=\sffamily\tiny, text=aonblue] {$p$};
  \draw[arr] ([yshift=-5.2mm]m0.east) -- (pred.west |- 0,36.3) node[midway, below=0.2pt, font=\sffamily\tiny] {$s,\;\mathit{Bad}(s)$};
  \draw[arr, draw=timrust] (sprev.east) -- (pred.west |- sprev.east) node[midway, above=0.4pt, font=\sffamily\tiny, text=timrust] {$s_{\text{prev}},\;i_{\text{prev}},\;C(s_{\text{prev}})$};

  \draw[draw=black!65, line width=0.45pt, fill=white, rounded corners=1.2pt] (3.5,3.0) rectangle (82.5,11.4);
  \node[align=center, font=\sffamily\tiny] at (43.0,7.2) {\textbf{Certifaiger} verifies 1-step inductiveness of $P'$ (bad = $\lnot P'$) directly on unfolded $M_0$:\\[-0.5pt]period-2 clock folding stays outside the TCB (extends to $2k{+}1$ copies for folded $k$-ind).};

\end{tikzpicture}
\caption{Parity-latch witness circuit certifying a two-step clock-folded invariant $\mathit{Inv}$ against the unfolded loaded model $M_0$. An auxiliary parity latch $p$ and an unconditional one-step shadow delay capturing $(s_{\text{prev}}, i_{\text{prev}})$ across the COI let Certifaiger discharge $\text{bad}=\lnot P'$ as a standard one-step invariant without trusting the clock-folding transformation.}
\label{fig:foldwitness}
\end{figure}

\subsection{External Witness Circuits and Two-Layer TCB}
\label{sec:certificates}
In-tool re-checking still shares the AIG loader and SAT solver with the engines. Passing \code{--certificate <dir>} removes InFormal from bit-level trust entirely. It writes $M_0$ in binary AIGER alongside a JSON manifest (\code{.cert.json}). UNSAFE verdicts emit a trace (\code{.trace}) checked by \code{aigsim}; SAFE verdicts emit a witness circuit (\code{.cert.aig}) checked by Certifaiger~\cite{yu2021certifaiger} with \code{aigtocnf} and Kissat. Four witness constructions are supported:
\begin{enumerate}
\item \textbf{One-step invariant (IC3 / BDD):} copies $M_0$'s cone and sets the witness bad output $\lnot P'$ to fire if $\mathit{Bad}$ holds or any lifted clause of $\mathit{Inv}$ fails.
\item \textbf{$k$-induction:} appends $k-1$ shift-register state copies with fill bits so Certifaiger checks bounded history and strengthening invariants directly.
\item \textbf{Two-step invariant (clock-folded IC3):} adds a parity latch $p$ and an unconditional one-step shadow delay $(s_{\text{prev}}, i_{\text{prev}})$ over the COI (Fig.~\ref{fig:foldwitness}), letting Certifaiger check the two-step invariant directly on unfolded $M_0$.
\item \textbf{Two-step $k$-induction (clock-folded $k$-induction):} extends the parity-latch witness to $2k+1$ remembered state copies anchored at step~0 in $\mathit{Init}$.
\end{enumerate}

\textbf{Two-layer TCB.} Soundness splits cleanly at $M_0$. Below $M_0$, for direct AIGER inputs with an externally confirmed certificate, zero lines of InFormal sit inside the TCB (only Certifaiger, \code{aigsim}, their AIGER reader, and Kissat are trusted). Above $M_0$, for SystemVerilog and Btor2 inputs, \code{svlang}, \code{sv-btor2}, the bit-blaster, and (for liveness) \code{l2s} stay inside the TCB. That upper boundary is guarded by fail-closed refusal, \code{sv-tests}, Annex~F SVA fuzzing, BtorSim replay, and three-way differential testing (Section~\ref{sec:svcompare}). Simple-path $k$-induction proofs with non-zero distinctness constraints, \code{informal-wbmc} array runs, and Btor2 models with non-constant initial states currently pass in-tool checks without external certificates. In-tool UNSAT queries do not yet emit SAT proof logs.

\subsection{Vacuity Detection and Minimal Conflict Cores}
\label{sec:vacuity}
Both in-tool checking and Certifaiger check only traces that satisfy all active assumptions ($C$). Contradictory assumptions therefore make every assertion vacuously SAFE~\cite{beer2001vacuity}. Enabled by default (\code{informal::set\_vacuity on}), InFormal runs a three-step vacuity gate for DV environment debug:
\begin{enumerate}
\item \textbf{Environment consistency (\code{check\_assumptions}).} Before proving, \code{informal-bmc} checks whether reset and assumptions allow a 20-step trace. If not, binary search finds the longest survivable trace length $L < 20$, and every proof in that run is tagged \code{vacuous (environment)} while keeping \code{proven} for Tcl script compatibility.
\item \textbf{Minimal conflicting-assumption core.} \code{svlang} writes each assumption as a named Btor2 \code{constraint} line. When $L < 20$, the session drops constraints greedily (up to 64 assumptions) to find a minimal conflicting subset (including \code{reset} when involved) where removing any one constraint lengthens the survivable trace.
\item \textbf{Precondition reachability covers.} After a conflict-free proof, for every proven assertion with an implication antecedent or procedural enable, \code{svlang} emits a hidden \code{<assertion>:precondition} cover sharing the assertion's clock, reset, \code{disable iff}, and initial-tick window. A replayed witness marks the assertion \code{[non-vacuous]} (or \code{[non-vacuous (cut points)]} under active \code{stopat}/black boxes); an unreachable cover marks it \code{vacuous}.
\end{enumerate}

\sectionproof{IV -- External Certificate Checks on Built-In \& RTL Models}{%
At \code{\INFHEADCOMMIT} on arm64 macOS, \code{scripts/certificate\_check.py --models tests/models} confirms 31/31 built-in verdicts with Certifaiger and \code{aigsim} (0 invalid). Those 31 checks cover 9 one-step invariants, 3 standard $k$-induction, 3 two-step folded invariants, 1 two-step folded $k$-induction, and 15 traces. Across all 27 unique Btor2 property, precondition, and witness models from \code{counter} and \code{fifo}, \code{informal check --certificate} confirms 27/27 verdicts externally (11 invariants, 3 $k$-induction, 13 traces; 0 invalid).}

\section{Open-Source Extensibility, Studies, and Benchmark Authoring}
\label{sec:extensibility}

Beyond daily block-level FPV, InFormal provides an open codebase for CAD tool engineers, verification researchers, and educators. Teams can run controlled trials, test new solver algorithms, attach alternative front ends, and author public SystemVerilog benchmarks without commercial license barriers.

\subsection{Safe Prototyping and Controlled Trials}
Two design choices make the codebase practical for method improvements:
\begin{itemize}
\item \textbf{Untrusted-zone safety net.} Because preprocessing and bit-level solving stay outside the TCB (Fig.~\ref{fig:tcb}), a CAD engineer testing a new AIG rewrite, IC3 generalization rule, or clause-sharing heuristic cannot produce silent false proofs. Any unsound candidate invariant or broken latch map is caught by the fresh-solver gate on $M_0$, checked independently by Certifaiger/\code{aigsim}, and shrunk by \code{informal reduce}.
\item \textbf{Deterministic local gate and frozen-binary measurement.} \code{scripts/check.sh} runs a 10-stage local gate: \code{tools.lock} checks, hygiene, \code{cargo fmt}, \code{clippy -D warnings}, workspace tests, BtorSim replay, \code{docgen --check}, all 12 lab scripts, Certifaiger/\code{aigsim} checks, and UI checks. For controlled multi-run studies, \code{scripts/measure.py} freezes an immutable binary with SHA-256 manifests and runs each model in a memory-capped cgroup with no swap. It waits for quiet outside CPU load and exits with status~1 on any contradiction.
\end{itemize}

\par\smallskip\noindent
\begin{tikzpicture}[baseline]
  \node[anchor=north west, inner xsep=5pt, inner ysep=3.5pt,
        text width=\dimexpr\columnwidth-11pt\relax,
        fill=aonblue!4, draw=black!18, line width=0.35pt] (qs) {%
    {\sffamily\scriptsize\bfseries\color{aonblue}Five-Minute Prototyping Loop for New Contributors}\\[-1pt]
    {\footnotesize
    1. Build once: \code{cargo build --release}\\
    2. Run quickstart: \code{informal shell examples/01-quickstart/counter/run.jg.tcl}\\
    3. Add a solver in \code{config/engines.toml} or a design in \code{bench/compare/cases.toml}\\
    4. Verify soundness before sharing: \code{scripts/check.sh --fast}}};
  \draw[draw=aonblue, line width=1.6pt] (qs.north west) -- (qs.south west);
\end{tikzpicture}\par\smallskip

\begin{figure}[t]
\centering
\begin{lstlisting}
# (a) config/engines.toml -- zero-recompile external engine
[[engine]]
name = "ric3-ic3"
program = "ric3"
args = ["check","--ui","false","--cex","--cert","{cert}",
        "{model}","ic3"]
cex_witness = true; validate_files = true
formats = ["aiger","btor2"]; domain = "bit-level"
kind = "ic3"; proves = true; finds_bugs = true
[engine.patterns]
safe = '(?m)^UNSAT$'; unsafe = '(?m)^SAT$'
\end{lstlisting}
\vspace{1.5pt}
\begin{lstlisting}[language=C]
// (b) crates/informal-engine/src/lib.rs -- native Rust trait
pub trait Engine: Send + Sync {
  fn name(&self) -> &str;
  fn capabilities(&self) -> Capabilities;
  fn check(&self, req: &CheckRequest, ctx: &RunContext)
      -> anyhow::Result<EngineResult>;
  fn shed_rank(&self) -> u32 { 1 }
}
\end{lstlisting}
\vspace{1.5pt}
\begin{lstlisting}
# (c) bench/compare/cases.toml -- declarative SV benchmark entry
[[case]]
name = "informal-fpv/fifo"; group = "informal"
files = ["tests/fpv/fifo/fifo.sv",
         "bench/compare/props/fifo_props.sv"]
top = "fifo"; reset = "!rst_n"
\end{lstlisting}
\vspace{-4pt}
\caption{Verified extension and benchmark seams condensed from the live repository (\code{\INFHEADCOMMIT}). (a) Adding an external solver takes one TOML block with certificate validation enabled. (b) Adding an in-process Rust engine implements four trait methods and inherits cancellation, memory shedding, \code{LemmaHub} sharing, and pre-prep checking. (c) Adding a SystemVerilog benchmark takes one \code{[[case]]} entry in \code{bench/compare/cases.toml}.}
\label{fig:extensibility}
\end{figure}

\subsection{Plugging In New Engines (Two Tiers)}
InFormal separates portfolio scheduling from solver implementation across two extension tiers (Fig.~\ref{fig:extensibility}a--b):
\begin{enumerate}
\item \textbf{TOML adapters (\code{config/\allowbreak engines.toml}).} Any external AIGER or Btor2 checker (such as rIC3~\cite{su2025ric3}, ABC~\cite{brayton2010abc}, or a custom prototype) plugs in through one \code{[[engine]]} TOML block parsed by \code{informal-engines-ext}. Each block sets supported formats, domain (\code{bit-level} or \code{word-level}), solver family, array support, group memory cap (\code{mem\_limit\_mb}), and file validation (\code{validate\_files = true}, rejecting corrupt proofs or unreplayable traces). When an AIGER-only binary receives a Btor2 model, \code{informal-engines-ext} automatically bit-blasts a binary AIGER file.
\item \textbf{Native in-process Rust trait (\code{informal-engine}).} Engineers writing a new Rust solver implement the four-method \code{Engine} trait (\code{name}, \code{capabilities}, \code{check}, and \code{shed\_rank}). Declarative \code{Capabilities} metadata routes models by format, state-bit ceiling, array presence, and effort level without hardcoding engine names in the scheduler. Through \code{RunContext}, native engines receive cooperative cancellation (\code{CancelToken}), memory-shedding hooks, live progress streaming, and optional cross-engine clause sharing (\code{LemmaHub}). Bit-level engines written against this trait plug straight into Section~\ref{sec:checks}'s pre-prep checker and Certifaiger writer.
\end{enumerate}

\subsection{Front-End and Multi-Domain Integration Seams}
InFormal separates hardware compilation from formal solving along three boundaries:
\begin{itemize}
\item \textbf{Direct SystemVerilog/SVA extension in \code{svlang}.} Adding a new RTL or SVA construct, formal-readiness lint rule, or opt-in lowering policy (\code{--skip-initial-checks}, \code{--isunknown-is-false}, \code{--x-zero}) happens in one pure-Rust compiler (\code{informal lower}) without touching the engines.
\item \textbf{Format-neutral Btor2 and AIGER~1.9 boundary.} External HDL, HLS, or equivalence front ends (such as Yosys, Chisel/FIRRTL, or miter tools like \code{svcc}~\cite{kubavat2026svcc} and \code{systemc-lp}~\cite{kubavat2026systemclp}) can emit Btor2 or AIGER directly. Calling \code{informal check} or \code{informal bitblast} gives them portfolio solving, fresh-solver checking, and Certifaiger/\code{aigsim} export.
\item \textbf{Multi-domain \code{svlang-sdk} bundle seam.} \code{svlang-sdk} (\code{\SDKTAG}~\cite{kubavat2026svlangsdk}) unifies SystemVerilog, UPF~3.1, SystemC~3.0, SDC, and SystemRDL/IP-XACT behind a frozen C11 ABI and Arrow tables. InFormal already reads \code{svlang-informal-bundle/v1} containers (\code{.svkdb}) via \code{informal-cli/src/bundle.rs}. This creates a clean path to merge its \INFDUPTOTAL{}-LOC parallel UPF, structural-graph, and MCP crates without rewriting solver code.
\end{itemize}

\subsection{Creating Reproducible SystemVerilog Benchmarks}
Open formal benchmarks often use stripped bit-level AIGER circuits that lose RTL signal names and SVA intent. InFormal's \code{bench/compare} suite provides a reusable differential benchmark runner for SystemVerilog RTL:
\begin{itemize}
\item \textbf{Declarative case authoring.} Adding a new design takes one \code{[[case]]} block in \code{bench/compare/cases.toml} (Fig.~\ref{fig:extensibility}c), listing sources, top module, defines, clock, reset, and any shipped \code{.sby} file.
\item \textbf{Independent property oracle and reset parity.} External baseline tools are pinned by release SHA-256 in \code{bench/compare/tools.toml}. Standalone \code{slang}~\cite{popoloski_slang} counts source assertions and covers independently so silent property drops cannot hide. Cycle-0 reset is aligned across flows by binding a small \code{RESET\_BIND} assumption module for SymbiYosys.
\item \textbf{Separated verdicts and idle-machine timing.} Multi-machine verdict sweeps (\code{--purpose verdicts}) append JSONL records and replace earlier runs cleanly. Timing runs (\code{--purpose timing}) refuse to start when more than 1.0 CPU core is busy over a 3-second \code{/proc/stat} check. Every cross-flow verdict mismatch is flagged in the generated Markdown report for trace inspection.
\end{itemize}

Table~\ref{tab:seams} maps each extension seam to its repo path and target CAD/DV workflow.

\begin{table}[t]
\caption{InFormal Open-Source Extension and Study Seams (\code{\INFHEADCOMMIT})}
\label{tab:seams}
\centering
\footnotesize
\setlength{\tabcolsep}{3.5pt}
\begin{tabularx}{\columnwidth}{@{}>{\raggedright\arraybackslash}p{1.95cm}>{\raggedright\arraybackslash}p{2.45cm}>{\raggedright\arraybackslash}X@{}}
\toprule
\textbf{Seam} & \textbf{Entry Point} & \textbf{CAD / DV Use Case} \\
\midrule
External engine & \code{config/\allowbreak engines.toml} & Drop in AIGER/Btor2 solvers with cert checks; zero Rust edits \\
Native engine & \code{Engine} trait (\code{informal-engine}) & Prototype IC3/CAR/IMC/word-level passes with auto checking \& \code{LemmaHub} \\
SV/SVA front end & \code{informal-svlang} / \code{svlang} & Add IEEE~1800 lowering, opt-in policies, or formal lint checks \\
IR / multi-domain & Btor2, AIGER, \code{bundle.rs} & Feed non-SV front ends, miters (\code{svcc}, \code{systemc-lp}), or \code{svlang-sdk} bundles \\
SV benchmarks & \code{bench/\allowbreak compare/\allowbreak cases.toml} & Author 3-way differential RTL suites with \code{slang} oracle \& idle timing \\
Study hygiene & \code{scripts/\allowbreak check.sh}, \code{measure.py} & Enforce 10-stage local gate, cgroup caps, and contradiction checks \\
\bottomrule
\end{tabularx}
\end{table}

\sectionproof{V -- Verified Extension Interfaces \& Gate Tests}{%
At \code{\INFHEADCOMMIT}, \code{cargo test --locked -p informal-engine -p informal-engines-ext -p informal-cli} passes all tests. Those tests verify \code{config/engines.toml} parsing, automatic Btor2-to-AIGER bit-blasting, withdrawal of corrupt certificates or unreplayable traces, and \code{svlang-informal-bundle/v1} loading. \code{scripts/check\_docs.py} confirms all 56 documentation files and 7 \code{docgen} manuals stay in sync.}

\section{Evaluation}
\label{sec:benchmarks}

We evaluate InFormal on two practical questions for RTL, DV, and CAD engineers. First, how accurately and quickly does \code{svlang} compile real open-source silicon RTL? Second, how does the full source-to-verdict flow compare against open-source SystemVerilog verifiers on shared designs? All measurements below come from local runs on one 16-core Linux host (AMD Ryzen~7 8745HS, 26~GB RAM) pinned to InFormal \code{\INFMEASCOMMIT} and \code{svlang} \code{\SVLMEASCOMMIT}.

\subsection{Front-End Conformance, 16-Repo Open-RTL Census, and Tcl Audit}
\label{sec:census}
\textbf{Standard conformance.} On CHIPS Alliance \code{sv-tests}~\cite{svtests} (commit \code{415ba5f934ef}), \code{svlang check} passes \textbf{\SVTESTSPASS{} of \SVTESTSTOTAL{} non-simulation tests (100.0\%)} with zero false rejections, zero false acceptances, zero crashes, and zero timeouts. The 4 skipped tests are simulation-only.

\textbf{Open-RTL lowering census.} To test real silicon RTL beyond small unit cases, \code{tools/quality/census.py} lowers every module in \CENSUSREPOS{} open-source hardware repos as a standalone top, checked against \code{slang}~\cite{popoloski_slang} (\code{12.1.0+d02b7cd}). Across \CENSUSTOTALMODS{} total modules, 617 cannot stand alone as tops due to required parameters or interface ports. Of the remaining \CENSUSSTRICTTOT{} valid tops, \code{svlang} lowers \textbf{\CENSUSSTRICTLOW{} (\CENSUSSTRICTPCT{})} under strict defaults. The rest include 335 unsupported modules, 107 wrongly rejected, 5 out of memory at 4~GB per worker, and 17 accepted where \code{slang} rejects. Of the resulting 1,120 netlists, \code{sv-btor2} writes 985 directly, 84 more once clocks are declared, and refuses 51. Explicit waivers (\code{--skip-initial-checks --isunknown-is-false}) raise lowering to \textbf{\CENSUSWAIVEDLOW{} of \CENSUSWAIVEDTOT{} (\CENSUSWAIVEDPCT{})}, where the 3-module denominator shift reflects standalone-top classification changes under waived checks. Table~\ref{tab:census} and Fig.~\ref{fig:eval}b break down representative repositories.

\textbf{Compilation speed.} Running \code{lowering\_bench.py} three times over all \CENSUSSTRICTLOW{} lowered tops (\LOWERLINES{} compiled lines) finishes parse through Btor2 emission in \textbf{\LOWERSECS{}} (\LOWERRATE{} lines/s). Median time is \LOWERMEDIAN{} per top (\LOWERMAX{} max), with \LOWERRSS{} peak RSS (8\% parse, 25\% elaborate, 65\% lower, 1\% Btor2). Front-end checking alone (\code{svlang check}) takes 15.76~s versus 9.20~s for C++ \code{slang}.

\textbf{Vendor Tcl script audit.} Running \code{informal shell --check} across \VENDORSCRIPTS{} public JasperGold and VC~Formal scripts from three open projects audited every script statically without elaboration. At \code{\INFMEASCOMMIT}, 1 of the \VENDORSCRIPTS{} scripts runs to completion. The audit flags 8 missing commands (collection helpers, grid/engine hooks, and report wrappers), 15 rejected semantic commands or options, and 7 ignored tuning options.

\begin{table}[t]
\caption{Open-RTL Front-End Census and Lowering Speed (\code{svlang} \code{\SVLMEASCOMMIT}, Strict Defaults)}
\label{tab:census}
\centering
\footnotesize
\setlength{\tabcolsep}{3.5pt}
\begin{tabularx}{\columnwidth}{@{}>{\raggedright\arraybackslash}Xrrrrr@{}}
\toprule
\textbf{Repository} & \textbf{Valid} & \textbf{Lowered} & \textbf{Rate} & \textbf{Time (s)} & \textbf{Peak MB} \\
\midrule
\code{scr1} & 37 & 37 & 100\% & 0.70 & 56 \\
\code{cv32e40x} & 32 & 31 & 97\% & 1.11 & 48 \\
\code{common\_cells} & 190 & 182 & 96\% & 1.88 & 326 \\
\code{cv32e40p} & 112 & 101 & 90\% & 1.94 & 353 \\
\code{verilog-axi} & 55 & 47 & 85\% & 1.64 & 208 \\
\code{biriscv} & 42 & 34 & 81\% & 0.19 & 31 \\
\code{caliptra-rtl} & 371 & 298 & 80\% & 20.70 & 319 \\
\code{picorv32} & 15 & 11 & 73\% & 0.20 & 21 \\
\code{opentitan} & 582 & 270 & 46\% & 9.87 & 195 \\
\code{ibex} & 27 & 10 & 37\% & 0.34 & 31 \\
6 other repos\textsuperscript{*} & 104 & 82 & 79\% & 1.36 & 62 \\
\midrule
\textbf{All \CENSUSREPOS{} repos (strict)} & \textbf{\CENSUSSTRICTTOT{}} & \textbf{\CENSUSSTRICTLOW{}} & \textbf{\CENSUSSTRICTPCT{}} & \textbf{39.92} & \textbf{353} \\
\textbf{With explicit waivers} & \textbf{\CENSUSWAIVEDTOT{}} & \textbf{\CENSUSWAIVEDLOW{}} & \textbf{\CENSUSWAIVEDPCT{}} & --- & --- \\
\bottomrule
\end{tabularx}
\\[2pt]
\raggedright\scriptsize\textsuperscript{*}\code{serv} (27/32), \code{basejump\_stl} (24/29), \code{tech\_cells\_generic} (9/12), \code{cvfpu} (8/10), \code{cva6} (8/14), and \code{pulp/axi} (6/7).
\end{table}

\begin{figure*}[t]
\centering
\begin{tikzpicture}
  \begin{axis}[
    name=svplot,
    ybar stacked,
    width=0.44\textwidth,
    height=4.8cm,
    bar width=16pt,
    ymin=0, ymax=1040,
    ylabel={Properties (of 945)},
    ylabel style={font=\sffamily\scriptsize, yshift=-2pt},
    symbolic x coords={InFormal,SymbiYosys,EBMC},
    xtick=data,
    xticklabel style={font=\sffamily\scriptsize\bfseries},
    ytick={0,200,400,600,800,945},
    yticklabel style={font=\sffamily\scriptsize},
    ymajorgrids=true,
    grid style={dashed, black!15},
    title={(a) End-to-End SystemVerilog Outcomes (167 Designs)},
    title style={font=\sffamily\footnotesize\bfseries, yshift=11pt},
    legend style={
      at={(0.5,1.01)}, anchor=south, legend columns=4,
      font=\sffamily\tiny, draw=none, fill=none,
      /tikz/every even column/.append style={column sep=4pt}
    },
    enlarge x limits=0.28
  ]
    \addplot+[ybar, fill=upfteal!88, draw=upfteal] coordinates {(InFormal,837) (SymbiYosys,467) (EBMC,134)};
    \addplot+[ybar, fill=aonblue!65, draw=aonblue] coordinates {(InFormal,0) (SymbiYosys,35) (EBMC,136)};
    \addplot+[ybar, fill=timrust!65, draw=timrust] coordinates {(InFormal,81) (SymbiYosys,10) (EBMC,6)};
    \addplot+[ybar, fill=black!22, draw=black!45] coordinates {(InFormal,27) (SymbiYosys,433) (EBMC,669)};
    \legend{Definite,Bounded,Undetermined,Refused}
  \end{axis}

  \node[font=\sffamily\tiny\bfseries, text=white] at ($(svplot.south west)!0.179!(svplot.south east) + (0,1.30cm)$) {837};
  \node[font=\sffamily\tiny\bfseries, text=white] at ($(svplot.south west)!0.500!(svplot.south east) + (0,0.74cm)$) {467};
  \node[font=\sffamily\tiny\bfseries, text=white] at ($(svplot.south west)!0.821!(svplot.south east) + (0,0.20cm)$) {134};

  \begin{axis}[
    at={(svplot.east)}, anchor=west, xshift=2.6cm,
    xbar,
    width=0.41\textwidth,
    height=4.8cm,
    bar width=6.2pt,
    xmin=0, xmax=114,
    xlabel={Strict Lowered Modules (\% of Valid Tops)},
    xlabel style={font=\sffamily\scriptsize, yshift=2pt},
    symbolic y coords={ibex,opentitan,picorv32,caliptra-rtl,biriscv,verilog-axi,cv32e40p,common\_cells,cv32e40x,scr1},
    ytick=data,
    yticklabel style={font=\sffamily\scriptsize},
    xtick={0,25,50,75,100},
    xticklabel style={font=\sffamily\scriptsize},
    xmajorgrids=true,
    grid style={dashed, black!15},
    title={(b) Strict Open-RTL Census (\code{svlang} \code{\SVLMEASCOMMIT})},
    title style={font=\sffamily\footnotesize\bfseries, yshift=11pt},
    nodes near coords={\pgfmathprintnumber\pgfplotspointmeta\%},
    nodes near coords style={font=\sffamily\tiny\bfseries, anchor=west, xshift=1pt},
    enlarge y limits=0.09
  ]
    \addplot[fill=aonblue!75, draw=aonblue] coordinates {
      (100,scr1)
      (97,cv32e40x)
      (96,common\_cells)
      (90,cv32e40p)
      (85,verilog-axi)
      (81,biriscv)
      (80,caliptra-rtl)
      (73,picorv32)
      (46,opentitan)
      (37,ibex)
    };
  \end{axis}
\end{tikzpicture}
\caption{End-to-end SystemVerilog flow coverage and open-RTL front-end census at pinned commits (\code{\INFMEASCOMMIT} / \code{\SVLMEASCOMMIT}). (a) Outcome breakdown across \CMPPROPS{} properties on \CMPDESIGNS{} SystemVerilog designs (Table~\ref{tab:svcompare}). (b) Strict standalone-top lowering rates across ten representative repositories of the 16-repo census (Table~\ref{tab:census}); \code{opentitan} and \code{ibex} contain time-zero \code{initial} checks and \code{\$isunknown} guards that intentionally fail closed under strict defaults and rise to \CENSUSWAIVEDPCT{} overall once explicitly waived.}
\label{fig:eval}
\end{figure*}

\begin{table*}[t]
\caption{End-to-End Evaluation on \CMPDESIGNS{} SystemVerilog Designs (\CMPPROPS{} Properties) Across Three Open Flows (\code{\INFMEASCOMMIT})}
\label{tab:svcompare}
\centering
\footnotesize
\setlength{\tabcolsep}{5pt}
\begin{tabular}{@{}lrrlrrrrr@{}}
\toprule
\textbf{Design set} & \textbf{Designs} & \textbf{Properties} & \textbf{Flow} & \textbf{Designs read} & \textbf{Definite} & \textbf{Bounded} & \textbf{Undetermined} & \textbf{Refused} \\
\midrule
InFormal tests & 17 & 85 & InFormal & 15 & 82 & 0 & 0 & 3 \\
 & & & SymbiYosys & 1 & 2 & 0 & 1 & 82 \\
 & & & EBMC & 15 & 45 & 31 & 1 & 8 \\
\midrule
SymbiYosys examples & 14 & 85 & InFormal & 13 & 61 & 0 & 0 & 24 \\
 & & & SymbiYosys & 14 & 32 & 35 & 9 & 9 \\
 & & & EBMC & 12 & 55 & 1 & 5 & 24 \\
\midrule
EBMC examples & 123 & 138 & InFormal & 123 & 57 & 0 & 81 & 0 \\
 & & & SymbiYosys & 0 & 0 & 0 & 0 & 138 \\
 & & & EBMC & 123 & 34 & 104 & 0 & 0 \\
\midrule
Third-party designs & \CMPTPDESIGNS{} & \CMPTPPROPS{} & InFormal & \CMPTPINFREAD{} & \CMPTPINFDEF{} & 0 & 0 & 0 \\
(\code{common\_cells}, OpenTitan) & & & SymbiYosys & 3 & 433 & 0 & 0 & 204 \\
 & & & EBMC & 0 & 0 & 0 & 0 & 637 \\
\midrule
\textbf{All designs} & \textbf{\CMPDESIGNS{}} & \textbf{\CMPPROPS{}} & \textbf{InFormal} & \textbf{\CMPINFREAD{}} & \textbf{\CMPINFDEF{}} & \textbf{0} & \textbf{\CMPINFUNDET{}} & \textbf{\CMPINFREF{}} \\
 & & & \textbf{SymbiYosys} & \textbf{\CMPSBYREAD{}} & \textbf{\CMPSBYDEF{}} & \textbf{\CMPSBYBND{}} & \textbf{\CMPSBYUNDET{}} & \textbf{\CMPSBYREF{}} \\
 & & & \textbf{EBMC} & \textbf{\CMPEBMCREAD{}} & \textbf{\CMPEBMCDEF{}} & \textbf{\CMPEBMCBND{}} & \textbf{\CMPEBMCUNDET{}} & \textbf{\CMPEBMCREF{}} \\
\bottomrule
\end{tabular}
\end{table*}

\subsection{Three-Way Comparison on SystemVerilog Sources}
\label{sec:svcompare}
To measure end-to-end verification from SystemVerilog source to verdict, we compared InFormal against SymbiYosys~\cite{symbiyosys} and EBMC~\cite{ebmc} using \code{bench/compare} (Section~\ref{sec:extensibility}).

\textbf{Setup.} The corpus covers \textbf{\CMPDESIGNS{} designs and \CMPPROPS{} properties} in four sets. These are 17 InFormal tests (dual-edge, gated-clock, liveness, \code{bind}, and unlabeled/loop immediate assertions), 14 SymbiYosys examples, 123 EBMC~6.2 benchmarks (\code{seven\_seg}, \code{thermocouple}, \code{uart\_transmit}, \code{PWM}, \code{gray}, \code{i2c}, \code{lcd}, \code{vga}), and \CMPTPDESIGNS{} third-party formal benches (PULP \code{common\_cells} and OpenTitan primitives). Every flow gets identical sources, top module, defines, clock, and reset. Standalone \code{slang}~\cite{popoloski_slang} counts source assertions and covers. Baseline binaries are pinned by SHA-256: OSS CAD Suite 2026-11-15 (SymbiYosys v0.70-9, Yosys 0.71+34~\cite{wolf2013yosys}, \code{yosys-slang}) and EBMC~6.2. SymbiYosys runs its shipped \code{.sby} script when present and three tasks (\code{smtbmc} prove, \code{abc pdr}, cover) otherwise. EBMC runs six modes (BMC, $k$-induction, BDD, IC3, plus liveness-to-safety with $k$-induction and BDDs), and InFormal runs its default portfolio. Only proven, counterexample, covered, and unreachable outcomes count as \emph{definite}; depth-20 bounded passes count as \emph{bounded}. Timeouts are 120~s per SymbiYosys or EBMC configuration (all properties together) and 60~s per property in InFormal. Without its liveness-to-safety flag, EBMC's plain BDD mode emits trace-free \code{REFUTED} on 96 liveness properties where its bounded check finds no depth-20 lasso. Its own \code{l2s} modes also disagree on all 11 overlapping refutations, so Table~\ref{tab:svcompare} counts plain-BDD liveness proofs but excludes trace-free refutations.

\textbf{Coverage and agreement.} As Table~\ref{tab:svcompare} and Fig.~\ref{fig:eval}a show, InFormal reads \textbf{\CMPINFREAD{} of \CMPDESIGNS{} designs (\CMPINFREADPCT{})} and decides \textbf{\CMPINFDEF{} properties}. Open SymbiYosys rejects most concurrent SVA syntax, reading 1 of 17 InFormal tests and 0 of 123 EBMC designs. Deterministic auto-naming of immediate assertions lets InFormal read 13 of 14 SymbiYosys examples (refusing only \code{picorv32-axicheck}, whose non-standard \code{restrict (...)} syntax \code{slang} and EBMC also reject). On that set, InFormal decides 61 properties versus SymbiYosys's 32 definite and 35 bounded. On the \CMPTPDESIGNS{} third-party benches, only \code{common\_cells/counter} fails elaboration in all three flows. Across the other \CMPTPINFREAD{} designs (five \code{common\_cells} blocks and all 7 OpenTitan primitives, with \code{skip\_initial\_checks on} where required), InFormal compiles all \CMPTPPROPS{} properties with zero refusals and decides \textbf{\CMPTPINFDEF{} of \CMPTPPROPS{} (100\%)}. That includes both arbiter \code{NoStarvation\_A} fairness proofs, while SymbiYosys reads 3 designs and EBMC reads none. On EBMC's 123 benchmarks, InFormal reads every design with zero refusals, proves 57 properties (including all 9 unbounded \code{always} checks in \code{PWM}), and leaves 81 undetermined at 60~s.

Across all pairs of flows deciding the same property, agreement is \textbf{\CMPAGREE{} of \CMPAGREETOT{} (\CMPAGREEPCT{})}. InFormal and SymbiYosys agree on \textbf{\CMPINFSBY{} of \CMPINFSBY{} (100\%)}, SymbiYosys and EBMC on \textbf{\CMPSBYEBMC{} of \CMPSBYEBMC{}}, and InFormal and EBMC on \textbf{\CMPINFEBMC{} of \CMPINFEBMCTOT{}}. Trace inspection attributes all three InFormal--EBMC differences to EBMC. On \code{both\_edges}, EBMC drops the clock and collapses both edges into one step. On two covers of \code{fifo-nofullskip}, EBMC reports \code{covered} with traces where the covered expression stays false in every cycle; InFormal proves both unreachable and SymbiYosys reaches neither up to depth~40.

\textbf{Runtime.} Table~\ref{tab:svtiming} reports median wall times over three sequential runs per flow on an idle host (0.11 busy cores at start). InFormal's median per-design wall times are 0.22~s on InFormal tests, 0.17~s on SymbiYosys examples, and 2.45~s on third-party designs. Set totals reflect per-property solving. In the SymbiYosys set, \code{divider} takes 7.3~s and \code{fib} takes 4.7~s of the 14.6~s total, beating SymbiYosys's 32.9~s total. In the third-party set, \code{lzc} (45.0~s), \code{ecc} (12.6~s), and both arbiter benches (\code{prim\_arbiter\_ppc} 42.4~s, \code{prim\_arbiter\_tree} 64.1~s) take 164.0~s of 176.5~s.

\begin{table}[t]
\caption{Median Wall Time (Seconds) Over Three Idle-Machine Runs for Designs Read by Each Flow (\code{\INFMEASCOMMIT})}
\label{tab:svtiming}
\centering
\footnotesize
\setlength{\tabcolsep}{4pt}
\begin{tabularx}{\columnwidth}{@{}>{\raggedright\arraybackslash}Xrrr@{}}
\toprule
\textbf{Design set} & \textbf{InFormal} & \textbf{SymbiYosys} & \textbf{EBMC} \\
\midrule
InFormal tests & 3.6 (15) & 2.0 (1) & 11.9 (15; 2 timeouts) \\
SymbiYosys examples & 14.6 (13) & 32.9 (14) & 214.2 (12; 17 timeouts) \\
Third-party designs & 176.5 (12) & 16.1 (3) & not read (0) \\
\bottomrule
\end{tabularx}
\end{table}

\sectionproof{VI -- Reproducible Empirical Baseline (\code{\INFMEASCOMMIT} / \code{\SVLMEASCOMMIT})}{%
Every count in Tables~\ref{tab:census}--\ref{tab:svtiming} and Fig.~\ref{fig:eval} comes from reproducible runs of \code{tools/quality/sv\_tests.py}, \code{census.py}, \code{lowering\_bench.py}, and \code{bench/compare/compare.py} pinned to \code{\INFMEASCOMMIT} and \code{\SVLMEASCOMMIT} on one 16-core Linux host with SHA-256 baseline checksums in \code{bench/compare/tools.toml}.}

\section{Related Work, Limitations, and Availability}
\label{sec:related}

\subsection{Related Work}
\textbf{Open SystemVerilog verification flows.} SymbiYosys~\cite{symbiyosys} runs formal tasks over Yosys~\cite{wolf2013yosys} and optionally \code{slang}~\cite{popoloski_slang}, while EBMC~\cite{ebmc} compiles Verilog and a fragment of SVA directly. InFormal contributes a pure-Rust IEEE~1800-2023 front end (\code{svlang}~\cite{kubavat2026svlang}) with position NFA, ROBDD-DFA, and fairness-loop SVA monitors. It pairs fail-closed diagnostics with an embedded JG/VCF Tcl shell, and Section~\ref{sec:svcompare} measures complementary coverage and high cross-tool agreement.

\textbf{Model-checking engines, certification, and vacuity.} InFormal's native solvers build on IC3~\cite{bradley2011ic3} with clause generalization, iterative invariant filtering, and multi-threaded clause sharing alongside $k$-induction~\cite{sheeran2000induction}. Standalone checkers such as ABC~\cite{brayton2010abc} and rIC3~\cite{su2025ric3} plug into \code{config/engines.toml} as external engines or cross-checks. For proof trust, InFormal keeps flip-flop merging (\code{scorr}), CNF simplification, and period-2 clock folding outside the TCB. It emits Certifaiger witness circuits~\cite{yu2021certifaiger} (including parity-latch witnesses for two-step folded proofs) and pairs proofs with antecedent-reachability vacuity~\cite{beer2001vacuity} and minimal assumption-conflict cores.

\textbf{Open-source pure-Rust and multi-domain verification stack.} InFormal shares \code{svlang}~\cite{kubavat2026svlang} with \code{svcc}~\cite{kubavat2026svcc} (SystemVerilog-to-SystemC equivalence checking) and \code{systemc-lp}~\cite{kubavat2026systemclp} (IEEE~1801 UPF equivalence backed by InFormal and Certifaiger). The companion \code{svlang-sdk} platform (tag \code{\SDKTAG}~\cite{kubavat2026svlangsdk}) extends this stack with a zero-dependency C++23/C11 multi-domain compiler spine across SystemVerilog, UPF, SystemC, SDC, and SystemRDL/IP-XACT.

\subsection{Limitations and Current Boundaries}
\label{sec:limitations}
\begin{itemize}
\item \textbf{Language coverage and two-state semantics.} Strict \code{svlang} lowering accepts \CENSUSSTRICTPCT{} of measured open-RTL modules (\CENSUSWAIVEDPCT{} with explicit waivers). VHDL and four-state \code{X}/\code{Z} propagation are not modeled in the baseline FPV flow. Free-input \code{X}/\code{Z} abstraction can weaken assumptions, and declared resets stay inactive after initialization.
\item \textbf{Assertion subset.} At \code{\SVLMEASCOMMIT}, unbounded \code{and}/\allowbreak\code{intersect}/\allowbreak\code{within}, \code{[->]}/\allowbreak\code{[=]} over multi-cycle sequences, non-boolean \code{until}/\allowbreak\code{s\_eventually} operands, multi-clock sequences, covers of unbounded \code{always}/\allowbreak\code{until}, and unbounded local-variable reassignments fail closed. Automata past Section~\ref{sec:sva}'s state or ROBDD caps also stop with an error.
\item \textbf{Engine and memory scope.} Large memories lowered to Btor2 arrays run through \code{informal-wbmc} without an unbounded array proof engine in the evaluated baseline, and \code{informal-wbmc} counterexamples are not yet replayed. Baseline liveness relies on \code{l2s} safety reduction rather than dedicated fair-cycle engines.
\item \textbf{Trusted base and vacuity bounds.} For SystemVerilog and Btor2 inputs, external certificates still trust \code{svlang}, \code{sv-btor2}, the bit-blaster, and \code{l2s}. Simple-path $k$-induction proofs with non-zero distinctness constraints lack witness circuits. Environment consistency checks default to 20 steps, and precondition covers check antecedent reachability rather than always-true consequents.
\item \textbf{Staged SDK consolidation and clocking.} Retiring InFormal's \INFDUPTOTAL{}-LOC parallel UPF, structural-graph, and MCP crates onto \code{svlang-sdk} (\code{\SDKTAG}) remains staged migration work. Divided and gated clocks follow InFormal's step model without commercial sign-off equivalence.
\end{itemize}

\subsection{Availability}
\label{sec:availability}
InFormal (\url{https://github.com/mayurkubavat/informal}) and \code{svlang} / \code{svlang-sdk} (\url{https://github.com/mayurkubavat/svlang}, latest SDK tag \code{\SDKTAG}) are released under the Apache-2.0 license; \code{svlang} is also published on \code{crates.io} (\code{svlang}) and PyPI (\code{pysvlang}). All third-party benchmark scripts, tool checksums (\code{tools.lock}, \code{bench/compare/tools.toml}), and local verification gates ship in the repository.

\section*{Acknowledgments}
Generative AI coding and editing assistants were used under the author's direction for code scaffolding, test generation, and copy-editing. All system architecture, formal encodings, experiments, and technical claims were designed, executed, and verified by the author, who bears sole responsibility for the manuscript.

\bibliographystyle{IEEEtran}
\bibliography{refs}

\end{document}